\documentclass{aastex701}

\usepackage{float} 
\usepackage{subcaption}
\usepackage{rotating}
\usepackage{amsmath}    
\usepackage{amssymb}
\usepackage{wasysym}
\usepackage{enumitem}
\usepackage{caption}
\usepackage{changepage}
\usepackage{graphicx}
\usepackage{booktabs}
\usepackage{tabularx}
\usepackage{adjustbox}
\usepackage{array}
\usepackage{gensymb}    
\usepackage{array}      
\usepackage{natbib}
\usepackage[version=4]{mhchem}
\usepackage{epstopdf}
\usepackage{graphicx}
\usepackage{CJK}

\submitjournal{AJ}
\journalinfo{Accepted for publication in The Astronomical Journal}
\begin{document}
\begin{CJK*}{UTF8}{gbsn}

\title{A Study of Supernova Remnant Distances Based on Extinction Jumps}

\author[orcid=0009-0002-7218-4614]{$^{*}$Jiachen Wei(魏嘉辰)}
\affiliation{Department of Physics,
               Hebei Key Laboratory of Photophysics Research and Application, 
               Hebei Normal University,
Shijiazhuang 050024, P. R. China}
\email{jcwei@stu.hebtu.edu.cn}

\author[orcid=0009-0001-4609-7069]{$^{*}$Yuhui Chen(陈玉辉)}
\affiliation{Department of Physics,
               Hebei Key Laboratory of Photophysics Research and Application, 
               Hebei Normal University,
Shijiazhuang 050024, P. R. China}
\email{yhchen@stu.hebtu.edu.cn}

\author[orcid=0000-0002-2473-9948]{Mingxu Sun(孙明旭)}
\affiliation{Department of Physics,
               Hebei Key Laboratory of Photophysics Research and Application, 
               Hebei Normal University,
Shijiazhuang 050024, P. R. China}
\email{mxsun@hebtu.edu.cn}

\author[orcid=0000-0003-3168-2617]{Biwei Jiang(姜碧沩)}
\affiliation{School of Physics and Astronomy,
               Beijing Normal University,
               Beijing 100875, P. R. China}
\email{bjiang@bnu.edu.cn}

\author[orcid=0000-0003-1359-9908]{Wenyuan Cui(崔文元)}
\affiliation{Department of Physics,
               Hebei Key Laboratory of Photophysics Research and Application, 
               Hebei Normal University,
Shijiazhuang 050024, P. R. China}
\email{cuiwenyuan@hebtu.edu.cn}

\author{Jizhao Lv(律吉照)}
\affiliation{Department of Physics,
               Hebei Key Laboratory of Photophysics Research and Application, 
               Hebei Normal University,
Shijiazhuang 050024, P. R. China}
\email{jzlv@stu.hebtu.edu.cn}

\author{Haoyang Niu(牛浩杨)}
\affiliation{Department of Physics,
               Hebei Key Laboratory of Photophysics Research and Application, 
               Hebei Normal University,
Shijiazhuang 050024, P. R. China}
\email{hyniu@stu.hebtu.edu.cn}

\author{Dejiang Wang(王德江)}
\affiliation{Department of Physics,
               Hebei Key Laboratory of Photophysics Research and Application, 
               Hebei Normal University,
Shijiazhuang 050024, P. R. China}
\email{djwang@stu.hebtu.edu.cn}

\author{Xi Wang(王茜)}
\affiliation{Department of Physics,
               Hebei Key Laboratory of Photophysics Research and Application, 
               Hebei Normal University,
Shijiazhuang 050024, P. R. China}
\email{xwang@stu.hebtu.edu.cn}

\author{Bingbing Wu(吴冰冰)}
\affiliation{Department of Physics,
               Hebei Key Laboratory of Photophysics Research and Application, 
               Hebei Normal University,
Shijiazhuang 050024, P. R. China}
\email{bbwu@stu.hebtu.edu.cn}

\author{Yitong Du(杜怡彤)}
\affiliation{Department of Physics,
               Hebei Key Laboratory of Photophysics Research and Application, 
               Hebei Normal University,
Shijiazhuang 050024, P. R. China}
\email{ytdu@stu.hebtu.edu.cn}

\correspondingauthor{Mingxu Sun}
\email{mxsun@hebtu.edu.cn}

\footnotetext{$^{*}$These authors contributed equally to this work.}

\received{2026 September 28}
\accepted{2026 December 29}

\begin{abstract}
The distance to a supernova remnant (SNR) is fundamental to determining its physical properties, including its physical size, age, and explosion energy. In this study, we apply the extinction-jump method to 310 Galactic SNRs from the Green (2025) catalog. Using the large-scale optical color-excess catalog of Yang et al. (2025) and the precise stellar distances derived from Gaia DR3 by Zhang \& Green (2025), we construct extinction--distance profiles toward 304 SNRs, among which 286 exhibit clearly identifiable extinction jumps. Multiple extinction jumps are common, including 65 sightlines with two jumps, 124 with three, and 97 with four, revealing complex, multi-layered dust structures. Through comparisons with independent distance measurements, we assess the possible associations between these extinction jumps and the corresponding SNRs. For 112 SNRs, at least one extinction-jump distance is consistent with previous measurements when uncertainties are taken into account. The more reliable distance constraints are predominantly within $\sim5$ kpc, beyond which the decreasing availability and precision of stellar distances limit the method's sensitivity and the identified jumps may instead trace foreground dust structures. Shell-type SNRs with extinction-jump distances consistent with previous measurements are mainly located in or near the Perseus, Local, and Sagittarius Arms and close to the Galactic plane. These extinction--distance profiles and extinction-jump distance candidates provide a useful dataset for studies of SNR distances, their Galactic spatial distribution, and the three-dimensional distribution of interstellar dust.

\end{abstract}

\section{Introduction}  
Supernova explosions have profound impacts on their surrounding interstellar environments. During an explosion, rapidly expanding ejecta drive strong shocks that propagate outward and interact with the circumstellar and interstellar media. Observational studies suggest that supernovae can have a dual effect on interstellar dust: shock waves may destroy pre-existing dust grains \citep{2015ApJ...799...50L}, while new dust grains can form within the supernova ejecta or in the cooling regions behind the shocks \citep{2007ApJ...666..955N}. Supernova remnants (SNRs) are the expanding structures produced by supernova explosions and may contain compact objects such as neutron stars \citep{1985ComAp..11...15S,1998AAS...193.6301K}. The distance to an SNR is a fundamental parameter for determining its physical properties, including its physical size, radiative luminosity, evolutionary age, ejecta mass, expansion velocity, and explosion energy. Moreover, for neutron stars associated with SNRs, accurate distance measurements are also important for constraining their intrinsic properties, such as radiative luminosity and thermal evolution \citep{2003ApJ...593L..89B,2004Sci...304..536L,2019LRCA....5....3P}.

At present, accurate distance measurements for SNRs remain challenging \citep{2022ApJ...940...63R}. One approach is to use the empirical relation between radio surface brightness and physical diameter, known as the $\Sigma-D$ relation, which links the radio surface brightness ($\Sigma$) of shell-type SNRs to their physical diameter ($D$) through $\Sigma_\nu \propto D^{-\beta}$ \citep{2013ApJS..204....4P,2014SerAJ.189...25P,1960ICRC....3..205S,1960SvA....4..243S}. However, distances derived from the $\Sigma-D$ relation typically have uncertainties of about 40\% \citep{1998ApJ...504..761C}, and their accuracy can be affected by several factors, including the evolutionary stage of the SNR \citep{2004A&A...422..943B}, the inhomogeneous distribution of the surrounding interstellar medium \citep{2024ApJ...974..236K,2016MNRAS.461.1421K}, and uncertainties in the measured angular diameter \citep{2003SerAJ.167...93G}.

Another commonly used approach is to estimate SNR distances from H~I or CO line velocities and absorption features. Such kinematic distance measurements depend strongly on the adopted Galactic rotation curve and, particularly for objects inside the solar circle, may suffer from the near--far distance ambiguity, in which a given radial velocity along the same line of sight can correspond to two different distance solutions \citep{2007ApJ...657L..25T,2008ApJ...677..292T,2012MNRAS.421.2593T}. In some cases, SNR distances can also be constrained through associations with other objects or structures, such as molecular clouds traced by CO emission \citep{2011ApJ...741...14B} and pulsars \citep{2009ApJ...700L.158G}. Other methods, such as those combining X-ray observations with Sedov evolutionary models \citep{2013AA...549A..53P}, are generally applicable only under specific physical conditions. For evolved SNRs, distances can also be constrained by comparing the extinction-corrected luminosity of the ultraviolet C~IV \(\lambda\lambda1548,1551\) emission lines with those of other well-studied SNRs \citep{2010ApJ...709..823K}. In addition, X-ray absorption measurements can be used to estimate the hydrogen column density ($N_{\rm H}$) along the line of sight and, together with its variation with distance, provide constraints on SNR distances, although the accuracy of this approach is limited by systematic uncertainties in the $N_{\rm H}$--distance relation \citep{2019PASJ...71...61S}.

In recent years, extinction-based methods have provided an important alternative for constraining SNR distances. By combining stellar extinction measurements with stellar distances, the distribution of interstellar dust along an SNR sightline can be traced in three dimensions, and abrupt increases in extinction potentially associated with the SNR can be used to constrain its distance. Two main approaches have been widely adopted. The first uses red clump stars as standard candles to construct extinction--distance relations. \citet{2020AA...639A..72W} combined data from the 2MASS, UKIDSS, and VVV surveys to estimate distances to 63 SNRs in the inner Galaxy, while \citet{2018ApJS..238...35S} used red clump stars from 2MASS to construct extinction--distance profiles and derived distance estimates for 15 SNRs. The second approach identifies extinction jumps in extinction--distance profiles along the sightlines toward SNRs. \citet{2018ApJ...855...12Z} combined 2MASS near-infrared photometry with APOGEE and LAMOST spectroscopic data to determine the distance to the Monoceros SNR. \citet{2019MNRAS.488.3129Y} systematically investigated the distances of 12 SNRs toward the Galactic anticenter using the three-dimensional extinction map of \citet{2019MNRAS.483.4277C}, providing new distance estimates for four SNRs. \citet{2020ApJ...891..137Z} combined multi-band photometric data from Gaia, 2MASS, and WISE with SDSS/LAMOST spectroscopy to determine distances to 32 SNRs. More recently, \citet{2025ApJ...988..176C} used Gaia DR3 data to uniformly determine distances to 44 SNRs associated with neutron stars through extinction distance analysis.  

\citet{2026AJ....171..307Z} and \citet{2026AJ....172..104L} combined three-dimensional dust extinction maps with CO observations to constrain SNR distances through molecular clouds associated with the remnants. Their method selects candidate CO velocity components associated with SNR-molecular cloud interactions based on previous observational evidence, and then identifies extinction jumps corresponding to the associated molecular clouds by combining the spatial distribution of CO emission with extinction distance relations. The distances to the molecular clouds can thus be determined and subsequently used to infer the distances to the SNRs. Since this method relies on reliable SNR-molecular cloud associations, its applicability is limited and cannot be readily extended to the entire SNR sample. 

Despite these advances, systematic extinction-based analyses of large SNR samples remain relatively limited, with previous studies generally focusing on samples containing only a few tens of SNRs. In this work, we extend the extinction-jump analysis to nearly the entire Green catalog \citep{2025JApA...46...14G}, aiming to systematically characterize extinction structures along SNR sightlines and investigate the extent to which these structures can provide constraints on SNR distances. We use the large-scale optical color-excess catalog of \citet{2025ApJS..278...38Y}, together with stellar distances derived from Gaia DR3 by \citet{2025Sci...387.1209Z}. After cross-matching and quality selection, we construct extinction--distance profiles along the sightlines toward 304 SNRs and further analyze the clearly identifiable extinction jumps in these profiles. By comparing these extinction-jump distance candidates with independent distance measurements from the literature, including the $\Sigma-D$ relation, kinematic distances, and other methods, we assess the possible associations between individual extinction jumps and the corresponding SNRs and further investigate the limitations of the extinction-jump method. The structure of this paper is as follows. 
Section~\ref{sec:style} describes the sample and data, section~\ref{sec:method} presents the extinction-jump model and fitting procedure, section~\ref{sec:results} presents the results and comparisons with other distance measurements, and section~\ref{sec:cite} summarizes our main conclusions.

\section{Sample and Data} \label{sec:style} 

\subsection{Supernova Remnant Catalog}

\begin{figure}
    \centering
    \includegraphics[width=0.8\linewidth]{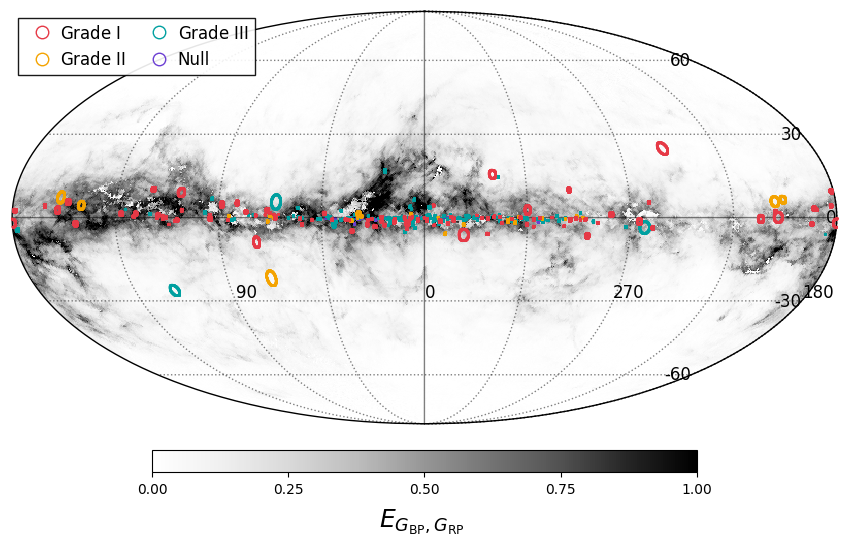}
    \caption{Spatial distribution of the 310 Galactic supernova remnants (SNRs) from the catalog of \citet{2025JApA...46...14G}, overlaid on the $E_{G_{\rm BP},G_{\rm RP}}$ map of \citet{2025ApJS..278...38Y}. The ellipses indicate the positions and angular extents of the SNRs. Red, orange, and green ellipses represent Grade I, Grade II, and Grade III SNRs in this work, respectively, while purple ellipses indicate SNRs for which no clearly identifiable extinction jumps are detected.}
    \label{snr-map1}
\end{figure}

The SNR catalog used in this study is the latest version of the Galactic SNR catalog compiled by \citet{2025JApA...46...14G}. This catalog has been continuously updated over several decades, with earlier versions published in \citet{1984MNRAS.209..449G,1988ApSS.148....3G,1991PASP..103..209G}, \citet{2002ISAA....5.....S}, and \citet{2004BASI...32..335G,2009BASI...37...45G,2014yCat.7272....0G,2019JApA...40...36G}. The current version incorporates literature published up to the end of 2023 and contains 310 SNRs. Compared with the previous version \citep{2019JApA...40...36G}, 21 new SNRs have been added, while five entries have been removed because they were confirmed to be H~II regions \citep{2019A&A...623A.105G,2021A&A...651A..86D}. For each SNR, the catalog provides Galactic coordinates, equatorial coordinates (J2000), angular size, morphological type (shell [S], filled-center [F], or composite [C]), 1~GHz flux density (when available), radio spectral index, and commonly used alternative names. Among the 310 SNRs, 287 have measured 1~GHz flux densities, of which 195 shell-type SNRs have reliable flux densities suitable for surface-brightness calculations. Their angular sizes range from arcminute-scale compact remnants to degree-scale extended remnants. Figure~\ref{snr-map1} presents the spatial distribution of the 310 SNRs selected for this study in Galactic coordinates, showing that most are concentrated near the Galactic plane ($|b|<5^\circ$), with a notable concentration toward the inner Galaxy.

It should be noted that the Galactic SNR sample is subject to observational selection effects and is therefore neither fully complete nor homogeneous. Compared with other SNR catalogs, such as \citet{2012AdSpR..49.1313F}, \citet{2025JApA...46...14G} places greater emphasis on the radio properties of Galactic SNRs. As discussed by \citet{2019JApA...40...36G,2025JApA...46...14G}, the identification of Galactic SNRs is primarily limited by the difficulty of detecting remnants with low radio surface brightness against the Galactic background emission and resolving remnants with small angular sizes, particularly young but distant ones. These selection effects also exhibit spatial dependence. For example, the stronger radio background emission toward the Galactic center makes low-surface-brightness SNRs more difficult to identify. In addition, the flux-density and surface-brightness limits of radio surveys may bias the observed sample toward intrinsically more luminous and higher-surface-brightness SNRs at larger distances (Malmquist bias). Confusion with foreground and background radio emission along the Galactic disk also makes distant SNRs with low surface brightness increasingly difficult to identify (distance-dependent confusion bias). The combined effects of these two biases may contribute to the observed increase in the median radio surface brightness of Galactic SNRs with heliocentric distance \citep{2026arXiv261214798U}. Consequently, the current Galactic SNR sample may be biased in terms of surface brightness, angular size, and spatial distribution, affecting the statistical representativeness of the sample adopted in this work.

\subsection{Stellar Extinction Data}

The extinction data used to trace dust along the lines of sight toward SNRs are taken from \citet{2025ApJS..278...38Y}. Based on ultraviolet photometry from GALEX \citep{2014Ap&SS.354..103B} and Swift/UVOT \citep{2005SSRv..120...95R}, together with $G_{\rm BP}$ and $G_{\rm RP}$ optical photometry from Gaia DR3 \citep{2023AA...674A...1G}, and supplemented by stellar atmospheric parameters from LAMOST \citep{2015RAA....15.1095L}, GALAH \citep{2021MNRAS.506..150B}, APOGEE \citep{2022ApJS..259...35A}, and the large-scale catalog based on Gaia XP spectra \citep{2023MNRAS.524.1855Z}, \citet{2025ApJS..278...38Y} derived color excesses for a large number of stars using the blue-edge method \citep{2021ApJS..254...38S} combined with a random forest regression algorithm. The combination of multi-band photometry and large-scale spectroscopic surveys provides accurate and reliable color-excess measurements. In this work, we use only the optical color excess $E_{G_{\rm BP},G_{\rm RP}}$ from this catalog, which contains measurements for 92,142,820 stars with a median uncertainty of approximately 0.01~mag. The large sample size provides a solid data foundation for tracing variations in extinction with distance along the sightlines toward SNRs.

\subsection{Stellar Distances}

Reliable stellar distances are essential for constructing extinction--distance profiles. We adopt the stellar distances derived by \citet{2025Sci...387.1209Z}. In that work, the authors used Gaia DR3 XP spectra (330--1050~nm) \citep{2023AA...674A...3M} and parallaxes, together with near- and mid-infrared photometry from 2MASS \citep{2006AJ....131.1163S} and WISE \citep{2014ApJ...783..122K}, respectively, to construct a data-driven empirical forward model that simultaneously estimates stellar atmospheric parameters ($T_{\rm eff}$, [Fe/H], and $\log g$), distances, and extinction, resulting in a comprehensive catalog of stellar parameters. The model effectively mitigates the degeneracy between stellar temperature and extinction. We adopt the stellar distances from this catalog as the primary input for our extinction-jump modeling.

\subsection{Stellar Sample Selection}

We cross-matched the 310 SNRs in the catalog of \citet{2025JApA...46...14G} with the extinction catalog of \citet{2025ApJS..278...38Y} and the stellar distance catalog of \citet{2025Sci...387.1209Z} to construct our working sample. For each SNR, we defined its elliptical boundary using the major and minor angular sizes and position angle provided in the SNR catalog and extracted all stars located within this region. We then applied quality cuts requiring $E_{G_{\rm BP},G_{\rm RP}}>-0.03$~mag, corresponding approximately to a $-3\sigma$ limit based on the median color-excess uncertainty of 0.01~mag, and a relative stellar distance uncertainty $<$ 30\%. After these selections, 304 SNR sightlines have reliable color-excess and distance measurements for further analysis, comprising a total of 1,083,608 stars with both $E_{G_{\rm BP},G_{\rm RP}}$ and distance estimates. Among these 304 sightlines, 286 exhibit clearly identifiable extinction-jump features in their extinction--distance profiles, while the remaining 18 show only weak or no clearly detectable extinction jumps. Detailed information on the sample is provided in Table~\ref{table1}.

\section{Method} \label{sec:method}

\subsection{Extinction Jump Model}

By combining the color excesses and distances of individual stars along a given line of sight, we can construct an extinction--distance profile and identify abrupt increases in extinction associated with discrete dust structures. Such extinction jumps provide candidate distances for an SNR when the corresponding dust structures are physically associated with the remnant. In this work, we model these features using the extinction-jump method, which has been widely applied to distance determinations of SNRs and molecular clouds \citep{2017MNRAS.472.3924C,2018ApJ...855...12Z,2019MNRAS.488.3129Y,2020ApJ...891..137Z,2020MNRAS.493..351C,2021ApJS..256...46S,2022MNRAS.511.2302G,2024AJ....168..203S,2025ApJ...988..176C}.

Our implementation follows the general framework of \citet{2021ApJS..256...46S,2024AJ....168..203S}, but focuses on modeling the discrete extinction jumps identified in the extinction--distance profiles. We assume that the observed color excess along each SNR sightline can be represented by the superposition of extinction-jump components produced by discrete dust structures, without introducing an additional diffuse-ISM component. Each extinction jump is described by an error-function profile:

\begin{equation}\label{eq:jump_mc}
E_i^{\rm jump}(d) = \frac{1}{2}\,\Delta E_i\,\left[1+\mathrm{erf}\left(\frac{d-d_{c,i}}{\sqrt{2}\,\delta d_i}\right)\right],
\end{equation}
\noindent where $\Delta E_i$ is the amplitude of the $i$th extinction jump, $d_{c,i}$ is the central distance of the jump, and $\delta d_i$ characterizes its width along the line of sight and its associated uncertainty. For sightlines containing multiple extinction jumps, the total color excess is modeled as the superposition of the individual jump components:

\begin{equation}\label{eq:multi_jump}
E(d)=\sum_{i=1}^{N_{\rm jump}}E_i^{\rm jump}(d),
\end{equation}

\noindent where $N_{\rm jump}$ is the number of identifiable extinction jumps along the sightline. In this work, we model sightlines exhibiting two, three, or four distinct extinction jumps.

We use the Markov Chain Monte Carlo (MCMC) method implemented with \texttt{emcee} \citep{2013PASP..125..306F} to derive the model parameters of individual extinction jumps. To robustly measure each extinction jump, we adopt a two-step fitting procedure with an iterative source-rejection strategy. We first perform an initial fit to determine the model parameters of each candidate extinction jump, including its central distance $d_{c,i}$ and jump amplitude $\Delta E_i$. Given the potentially complex, multi-layered dust structures along the sightlines toward SNRs, the overlap of different dust structures along the line of sight and the spatial inhomogeneity of the dust distribution may cause stars located beyond the same candidate extinction jump to experience substantially different amounts of extinction. Consequently, some stars may exhibit color excesses significantly lower than the corresponding jump amplitude and may affect the fitted extinction-jump parameters. To reduce the influence of such sources, after the initial fit we remove stars that simultaneously satisfy $d_{\star}>1.1\,d_{c,i}$ and $E_{G_{\rm BP},G_{\rm RP}}<\Delta E_i/3$. We then refit the remaining stellar sample, fixing $d_{c,i}$ to the best-fitting value obtained from the initial fit while re-estimating $\Delta E_i$. To further reduce the influence of these low-color-excess sources, we iteratively repeat the source-rejection and refitting procedure using the same selection criteria until no additional stars are removed. The resulting jump distance and jump amplitude are adopted as the final measurements for each extinction jump. The final sample comprises a total of 821,859 stars with both \(E_{G_{\rm BP},G_{\rm RP}}\) and distance estimates.

\begin{figure}
    
    \centering
    \begin{subfigure}[b]{\textwidth}
        \centering
        \includegraphics[width=0.8\textwidth]{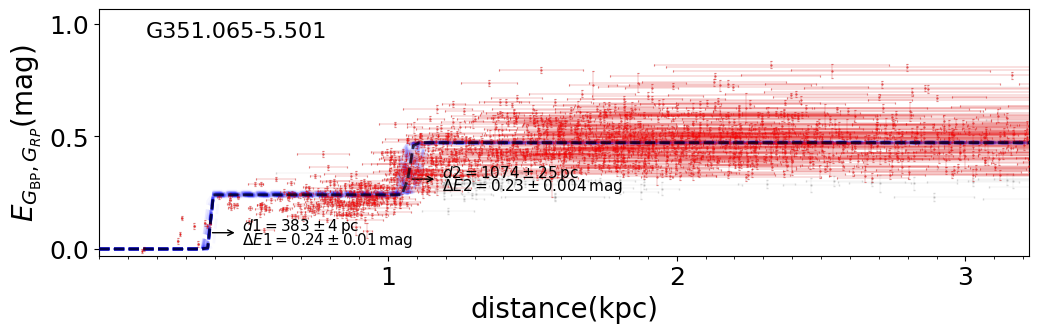}
        \label{yici}
    \end{subfigure}
    \medskip
    \begin{subfigure}[b]{\textwidth}
        \centering
        \includegraphics[width=0.8\textwidth]{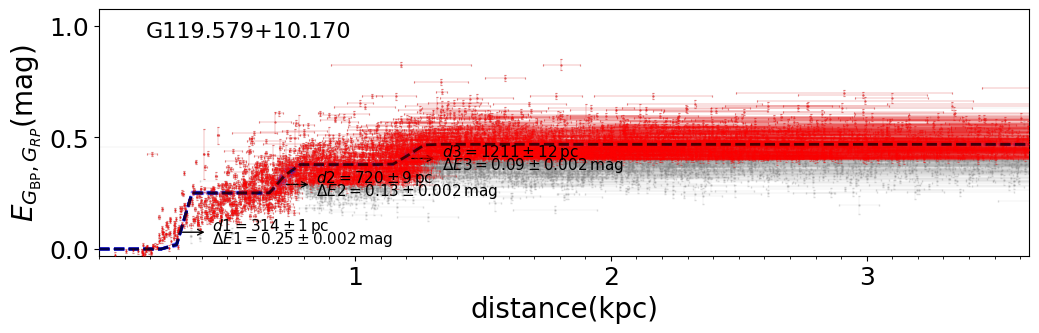}
        \label{erci}
    \end{subfigure}
    \begin{subfigure}[b]{\textwidth}
        \centering
        \includegraphics[width=0.8\textwidth]{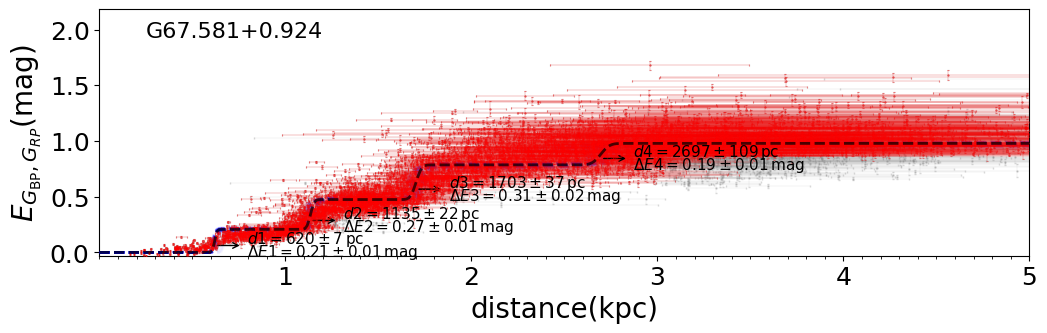}
        \label{sanci}
    \end{subfigure}
    \caption{Examples of extinction--distance profiles exhibiting multiple extinction jumps along the sightlines toward SNRs. From top to bottom, the sightlines toward G351.065-5.501, G119.579+10.170, and G67.581+0.924 exhibit two, three, and four extinction jumps, respectively. The red points show the distribution of stars along each sightline in the distance--color-excess plane, with the error bars indicating the corresponding measurement uncertainties. The black dashed lines show the best-fitting extinction-jump models, while the blue dashed lines show the results of 100 resampled fits used to estimate the uncertainties.
    (The complete figure set of 286 profiles will be available in the online journal.)}
    \label{duoci}
\end{figure}

To evaluate and propagate the effects of uncertainties in stellar distances and color excesses on the fitting results, we generate 100 Monte Carlo realizations for each SNR sightline by resampling the stellar measurements according to their uncertainties. The extinction-jump model is fitted independently to each realization. For each model parameter, the final uncertainty is estimated from the half-width of the central 68\% interval of the best-fitting values obtained from the 100 realizations. This procedure propagates the observational uncertainties in stellar distances and color excesses and evaluates their effects on the measured extinction-jump distances and amplitudes, while reducing the sensitivity of the final results to individual stellar measurements. Figure~\ref{duoci} shows representative extinction--distance profiles and model fits for the sightlines toward G351.065-5.501, G119.579+10.170 and G67.581+0.924, which exhibit two, three, and four extinction jumps, respectively.


\section{Results and Discussions}\label{sec:results}

\subsection{The SNR Distances}

\begin{figure}
    \centering
    \includegraphics[width=0.75\linewidth]{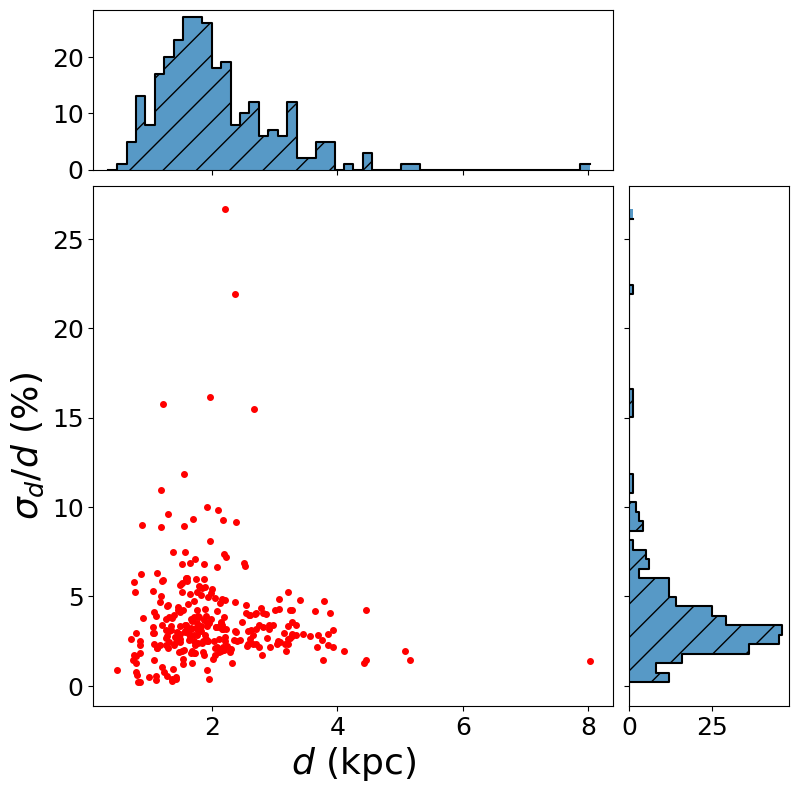}
    \caption{Distribution of the extinction-jump distances measured in this work and their relative uncertainties. The red points represent individual measurements, while the top and right histograms show the one-dimensional distributions of distance and relative uncertainty, respectively.}
    \label{fig:distance_error}
\end{figure}

Based on the extinction-jump model, we construct extinction--distance profiles along the sightlines toward 304 SNRs in the catalog of \citet{2025JApA...46...14G}. Among these sightlines, 286 exhibit clearly identifiable extinction-jump features and constitute the primary sample for the subsequent analysis. Multiple extinction jumps are commonly found along these sightlines: 65 sightlines exhibit two jumps, 124 exhibit three, and 97 exhibit four. No sightline exhibits only a single extinction jump, mainly because the boundary of the Local Bubble generally produces an extinction structure, while the SNR itself may also correspond to an extinction jump. Therefore, at least two extinction jumps can generally be identified along the sightlines toward the SNRs. These multiple jumps indicate the presence of complex, multi-layered dust structures at different distances along the lines of sight toward the SNRs. It should be emphasized that these extinction jumps are not necessarily physically associated with the corresponding SNRs. Instead, they provide multiple candidate dust-layer distances, and independent distance information is therefore required to assess which, if any, of the identified jumps is associated with each SNR. Figure~\ref{fig:distance_error} shows the distribution of the fitting uncertainties of the extinction-jump distances as a function of distance, together with histograms of the distance and fitting-uncertainty distributions. The more reliable SNR distance constraints identified through subsequent comparisons with independent measurements are predominantly concentrated within $\sim5$~kpc. At larger distances, the decreasing availability and precision of stellar distance measurements, together with the reduced number of observable background stars in regions of high extinction, limit the sensitivity of the extinction-jump method, and the identified jumps may instead trace closer foreground dust structures \citep{2020ApJ...891..137Z,2025ApJ...988..176C}.

\subsection{Comparison with Previous Extinction-based Distance Measurements}

\begin{figure}
    \centering
    \includegraphics[width=0.75\linewidth]{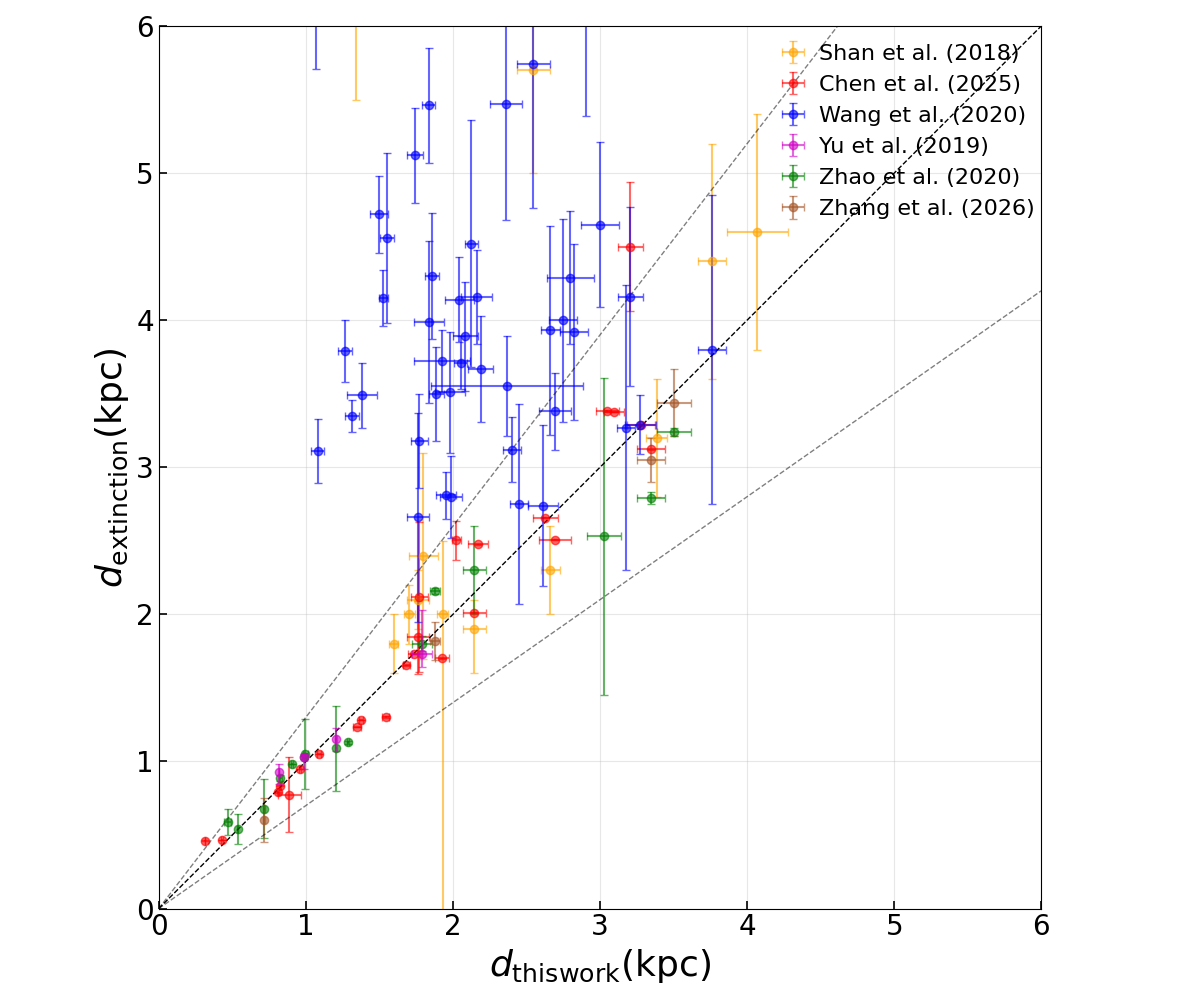}
    \caption{Comparison between the extinction-jump distances derived in this work and those reported in previous extinction-based studies. The black dashed line denotes the one-to-one relation ($y=x$), and the gray dashed lines indicate deviations of $\pm30\%$ ($y=1.3x$ and $y=0.7x$). Points between the two gray dashed lines agree within 30\%.}
    \label{fig:duibi_xg}
\end{figure}

To assess the extinction-jump distance candidates obtained in this work, we first compare them with previous SNR distance measurements based on stellar extinction, as shown in Figure~\ref{fig:duibi_xg}. The comparison includes the extinction-jump studies of \citet{2025ApJ...988..176C}, \citet{2020ApJ...891..137Z}, \citet{2019MNRAS.488.3129Y}, and \citet{2026AJ....171..307Z}, for which 25, 15, 4, and 4 high-quality SNR measurements are available, respectively. In \citet{2025ApJ...988..176C}, the selected sample consists of 17 Grade A and 8 Grade B measurements. We also include distance measurements based on red clump stars from \citet{2020AA...639A..72W} and \citet{2018ApJS..238...35S}, which provide 43 and 15 high-quality measurements, respectively. These comparisons provide a direct assessment of the consistency between the extinction structures identified in this work and those inferred from previous extinction-based studies.

For the SNRs in common with the extinction-jump studies of \citet{2025ApJ...988..176C}, \citet{2020ApJ...891..137Z}, \citet{2019MNRAS.488.3129Y}, and \citet{2026AJ....171..307Z}, 36 high-quality measurements are available for comparison. Among them, 35 SNRs have distance differences of less than 30\% between at least one extinction-jump distance identified in this work and the corresponding literature value when the measurement uncertainties are taken into account. Here and throughout this paper, the relative distance difference is defined as $|d_{\rm literature}-d_{\rm this~work}|/d_{\rm this~work}$, where $d_{\rm literature}$ and $d_{\rm this~work}$ represent the literature distance and the extinction-jump distance obtained in this work, respectively. The remaining 1 SNR shows a difference exceeding this criterion. The relatively high level of agreement indicates that the prominent extinction structures independently identified in different extinction-based studies are generally consistent along these common sightlines. The only SNR that does not satisfy the above consistency criterion is G119.579+10.170 (G119.5+10.2). \citet{2025ApJ...988..176C} reported a distance of 0.462 kpc, whereas we identify three distinct extinction jumps along this line of sight, as shown in Figure~\ref{duoci}, located at $314\pm1$, $720\pm9$, and $1211\pm12$ pc, respectively. The discrepancy between the two results may be related to the different treatments of the extinction structures along this complex line of sight. The former study primarily describes the rapid increase in extinction with distance as a prominent extinction structure, whereas our analysis further resolves it into multiple discrete extinction jumps. Notably, the distance of 0.462 kpc reported in the literature lies between the first and second extinction jumps identified in this work. Therefore, the difference does not necessarily indicate a significant inconsistency in the overall extinction distributions inferred by the two studies, but may instead reflect different decompositions and physical interpretations of the multiple extinction structures along the line of sight.

In contrast, the comparison with the red-clump-based distance measurements of \citet{2020AA...639A..72W} and \citet{2018ApJS..238...35S} shows a more pronounced systematic difference. Among the 49 SNRs in common, 21 (42.9\%) have distance differences of less than 30\% when the measurement uncertainties are taken into account. The remaining 28 SNRs (57.1\%) show differences exceeding this criterion, with the extinction-jump distances identified in this work generally being smaller than the corresponding red-clump-based distances. This systematic difference may be related to the limited sensitivity of our stellar sample to extinction structures at large distances. As the distance increases, the number and precision of stellar distance measurements available for tracing the extinction--distance relation gradually decrease, making distant extinction jumps more difficult to identify reliably. Consequently, for potentially distant SNRs, a prominent extinction jump detected in our analysis may instead correspond to a closer foreground dust layer rather than to the SNR itself. This comparison further demonstrates that independent distance information is needed to assess whether a physical association exists between an extinction jump and its corresponding candidate SNR.

\subsection{Comparison with the $\Sigma-D$ Relation}
The classical radio surface brightness--diameter ($\Sigma-D$) relation is an empirical statistical relation that is not universally applicable to all types of SNRs and has substantial intrinsic scatter. Nevertheless, it can provide an independent statistical reference for the physical scales of SNRs. If the physical diameter $D$ calculated from an extinction-jump distance candidate $d$ in this work is consistent with the radio $\Sigma-D$ relations from previous studies, this consistency can provide independent support for the candidate distance. Since no standard $\Sigma-D$ relation is applicable to all SNRs, we adopt several relations established under different conditions for comparison. \citet{2005MNRAS.360...76A} emphasized the influence of interstellar medium density on the $\Sigma-D$ relation and showed that the relations may differ between SNRs in dense molecular-cloud environments and those in low-density environments. \citet{2013ApJS..204....4P} and \citet{2014SerAJ.189...25P} calibrated the $\Sigma-D$ relation for shell-type SNRs, while \citet{2019JApA...40....7H} theoretically derived different $\Sigma-D$ relations for shell-type SNRs in the adiabatic and radiative phases. The power-law indices $\beta$ reported in these studies span a broad range from approximately 2.5 to 6. \citet{2019SerAJ.199...23S} updated the empirical $\Sigma-D$ relation using a calibration sample of 110 Galactic SNRs and investigated the effects of different sample selection criteria through orthogonal fitting and kernel density smoothing. \citet{2025SerAJ.211...45U} further updated the $\Sigma-D$ relation using a more strictly selected sample of 69 shell-like Galactic SNRs with reliable distance estimates, applying both orthogonal fitting and kernel density smoothing.

\citet{2025JApA...46...14G} provides the morphological classifications and 1~GHz flux densities of Galactic SNRs, among which 195 have reliable flux-density measurements. Among the 286 SNR sightlines with clearly identifiable extinction jumps in this work, 109 shell-type SNRs have reliable flux-density measurements and are selected for comparison with the previously established radio surface brightness--diameter ($\Sigma-D$) relations. For each extinction-jump distance candidate $d$, the corresponding physical diameter $D$ is calculated from the angular diameter $\theta$ as $D=\theta d$. The radio surface brightness at 1~GHz, $\Sigma_{1\,\mathrm{GHz}}$, is calculated from the integrated flux density $S_{1\,\mathrm{GHz}}$ and the major and minor angular diameters, $\theta_{\mathrm{maj}}$ and $\theta_{\mathrm{min}}$, provided by \citet{2025JApA...46...14G}, according to
\begin{equation}
\Sigma_{1\,\mathrm{GHz}}
=
1.505\times10^{-19}
\frac{S_{1\,\mathrm{GHz}}}
{\theta_{\mathrm{maj}}\theta_{\mathrm{min}}}
\quad
\mathrm{W\,m^{-2}\,Hz^{-1}\,sr^{-1}},
\end{equation}
where $S_{1\,\mathrm{GHz}}$ is in Jy, and $\theta_{\mathrm{maj}}$ and $\theta_{\mathrm{min}}$ are in arcminutes.

\begin{figure}
    \centering
    \includegraphics[width=0.75\linewidth]{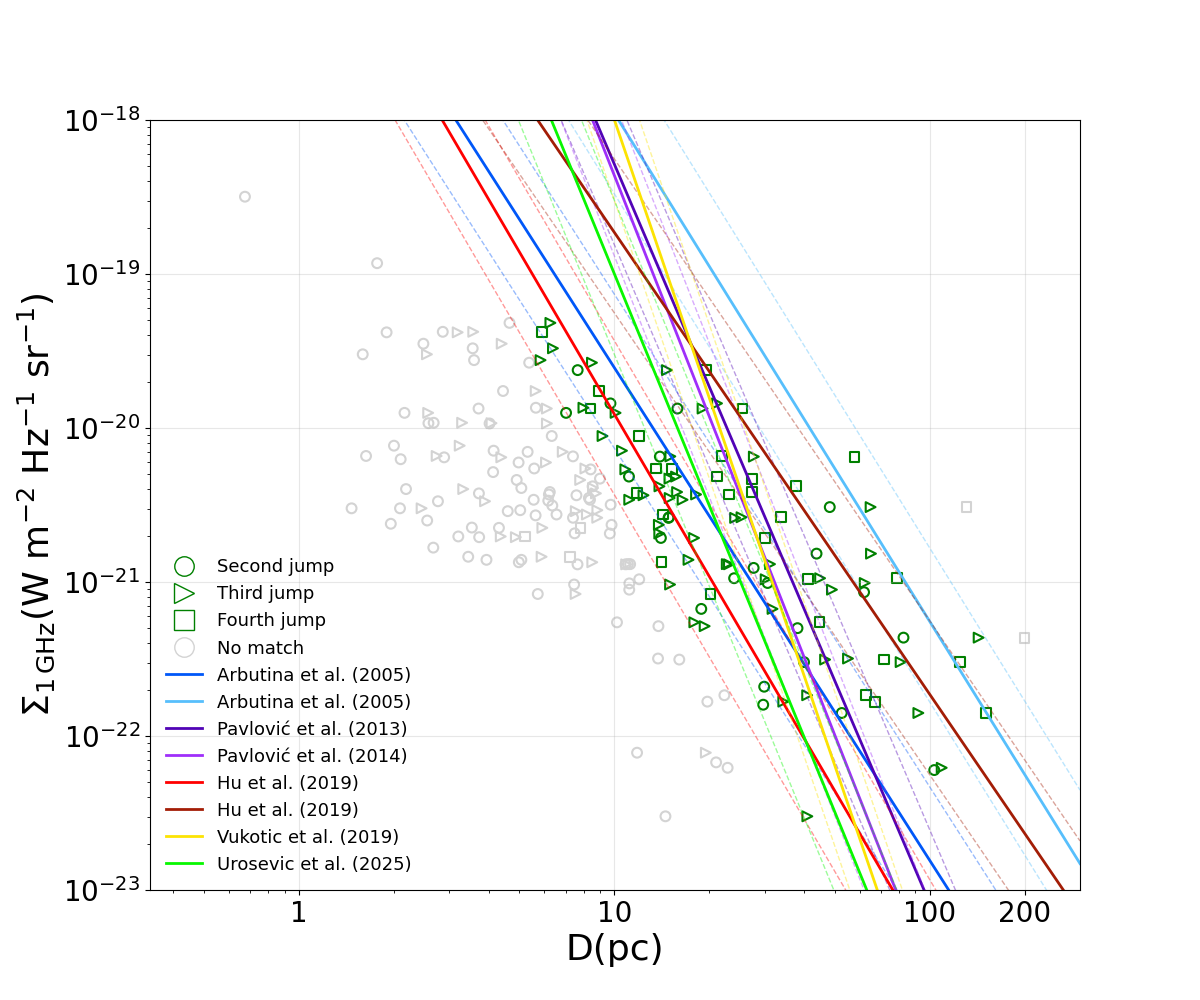}
    \caption{Comparison of the physical diameters inferred from the extinction-jump distances obtained in this work with different $\Sigma-D$ relations. Circles ($\Circle$), triangles ($\triangle$), and squares ($\square$) represent the second, third, and fourth extinction jumps along a given line of sight, respectively. The colored solid lines show the adopted $\Sigma-D$ relations, while the corresponding dashed lines indicate the range $0.3<R<3$. Green symbols denote measurements consistent with at least one of the adopted $\Sigma-D$ relations within this range, while dark-gray symbols denote those inconsistent with all of them.}
    \label{fig:xigemaD}
\end{figure}

We adopt the $\Sigma-D$ relations and their statistical scatter ranges presented by \citet{2005MNRAS.360...76A}, \citet{2013ApJS..204....4P}, \citet{2014SerAJ.189...25P}, \citet{2019JApA...40....7H}, \citet{2019SerAJ.199...23S} and \citet{2025SerAJ.211...45U} as comparison benchmarks. Figure~\ref{fig:xigemaD} shows the distribution of the $(D,\Sigma_{1\,\mathrm{GHz}})$ data points derived using the extinction-jump distance candidates obtained in this work, together with the adopted $\Sigma-D$ relations and their statistical scatter ranges. To quantify the consistency, we define
\begin{equation}
R=\frac{\Sigma_{\mathrm{obs}}}{\Sigma_{\mathrm{pred}}},
\end{equation}

where $\Sigma_{\mathrm{obs}}$ is the observed radio surface brightness calculated above, and $\Sigma_{\mathrm{pred}}=A D^{-\beta}$ is the surface brightness predicted by the literature $\Sigma-D$ relation. If a candidate distance satisfies $0.3<R<3$ for at least one of the adopted $\Sigma-D$ relations, we consider the candidate distance to be consistent with the $\Sigma-D$ relation and use this consistency as an independent criterion in the subsequent reliability classification of the SNR distances. Among the 109 shell-type SNRs used in this comparison, 66 (60.6\%) have extinction-jump distance candidates that satisfy the adopted $\Sigma-D$ criterion when the distance measurement uncertainties are taken into account. The remaining 43 SNRs (39.4\%) have physical diameters inferred from the candidate distances that are smaller than those expected from the $\Sigma-D$ relations at the corresponding radio surface brightnesses. This systematic tendency toward smaller diameters may be partly related to the limited sensitivity of the extinction-jump method to distant SNRs, in which case the detected extinction jumps may instead correspond to closer foreground dust structures.

In addition, we directly compare the extinction-jump distance candidates obtained in this work with the distances derived from the $\Sigma-D$ relation by \citet{2013ApJS..204....4P}, \citet{2014SerAJ.189...25P}, \citet{2019SerAJ.199...23S} and \citet{2025SerAJ.211...45U}. For \citet{2013ApJS..204....4P}, 39 of the 186 SNRs in common (21.0\%) have distance differences of less than 30\% when the measurement uncertainties are taken into account. For \citet{2014SerAJ.189...25P}, 45 of the 203 SNRs in common (22.2\%) have distance differences of less than 30\% when the measurement uncertainties are taken into account. For \citet{2019SerAJ.199...23S}, 5 of the 11 SNRs in common (45.5\%) have distance differences of less than 30\% when the measurement uncertainties are taken into account. For the $\Sigma-D$-based distances reported by \citet{2025SerAJ.211...45U}, 31 of the 154 SNRs in common (20.1\%) have distance differences of less than 30\% when the measurement uncertainties are taken into account. In addition, we compare our extinction-jump distance candidates with the reference distances of the calibration sample adopted in their work. Among the 61 SNRs in common, 21 (34.4\%) have distance differences of less than 30\% when the measurement uncertainties are taken into account. We use this consistency with previously derived $\Sigma-D$ distances as another independent criterion in the subsequent reliability classification of the SNR distances.

\subsection{Comparison with Kinematic Distances and Other Methods}

The kinematic distance method, which converts the line-of-sight velocities of interstellar medium tracers (e.g., \ce{HI} or \ce{CO} molecular gas) into distances using Galactic rotation curve models \citep{2018AJ....155..204R,2010ASPC..438..365L}, is a widely used independent method for SNR distance determination. In addition, we compile distance estimates from the literature obtained using other methods, including proper motion +$v_{\rm shock}$\citep{2016ApJ...817...36S}, proper motion +$v_{\rm exp}$\citep{2010ApJ...725..894H}, pulsar wind nebula association \citep{2008ApJ...681..320R}, pulsar association \citep{2009ApJ...700L.158G}, CO cloud association \citep{2016ApJ...833....4Z}, HI cloud association \citep{2025RAA....25i5001L}, MC association \citep{2011ApJ...741...14B}, radio morphological association \citep{2007MNRAS.374.1441S},  associated objects \citep{2015MNRAS.448.3196D}, parallax measurements \citep{2019ApJ...871...92F}, X-ray absorption \citep{2004PASJ...56.1059Y}, NaI and CaII absorption \citep{2024ApJ...968..136K}, as well as estimates based on shock model \citep{2013AA...549A..53P} and C IV luminosity \citep{2010ApJ...709..823K}. These distance measurements provide a broader set of independent references for evaluating the extinction-jump distance candidates obtained in this work.

\begin{figure}
    \centering
    \includegraphics[width=0.75\linewidth]{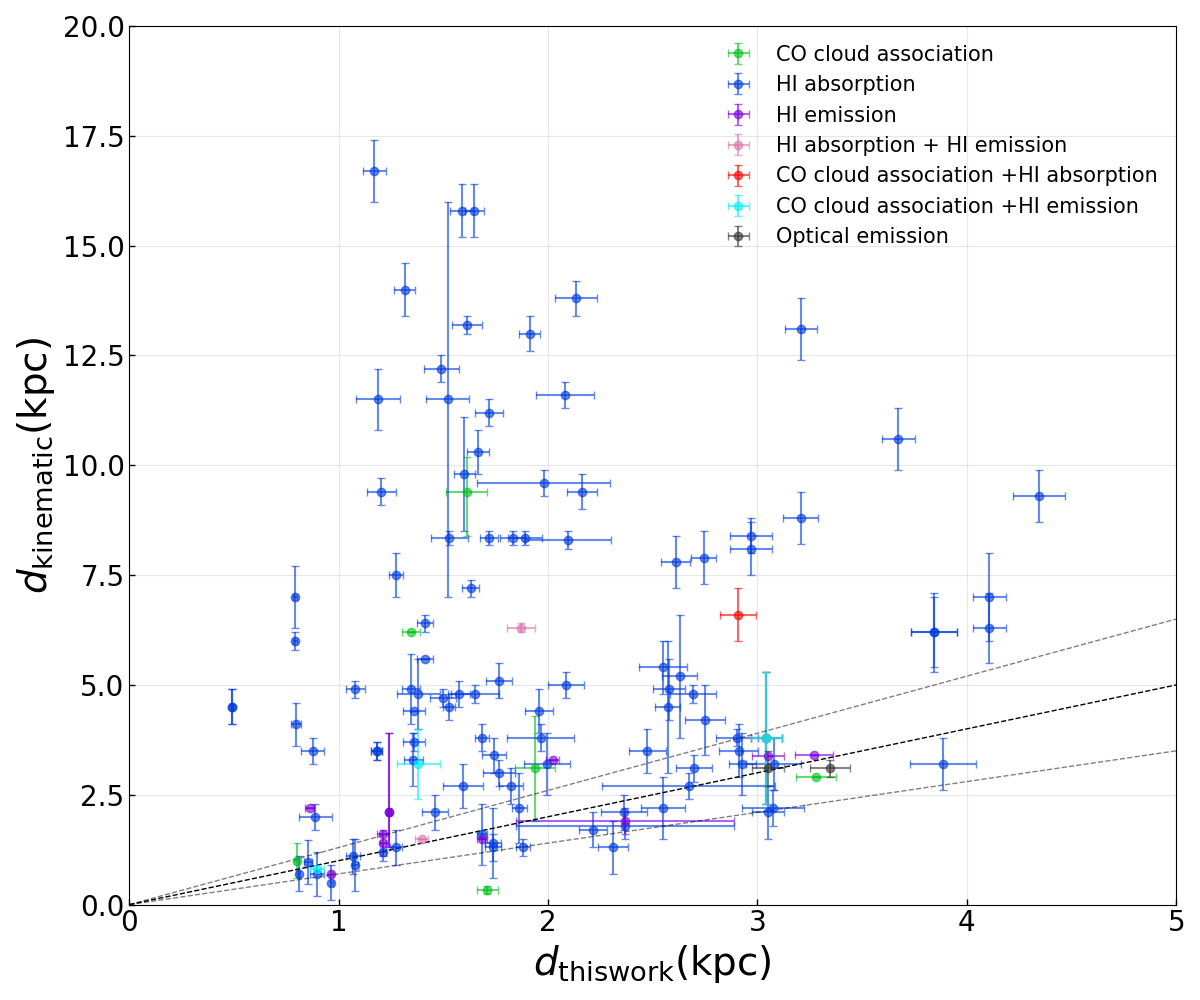}
    \caption{Same as Figure~\ref{fig:duibi_xg}, but for the comparison with kinematic distances from the literature.}
    \label{fig:kin_comparison}
\end{figure}

\begin{figure}
    \centering
    \includegraphics[width=0.75\linewidth]{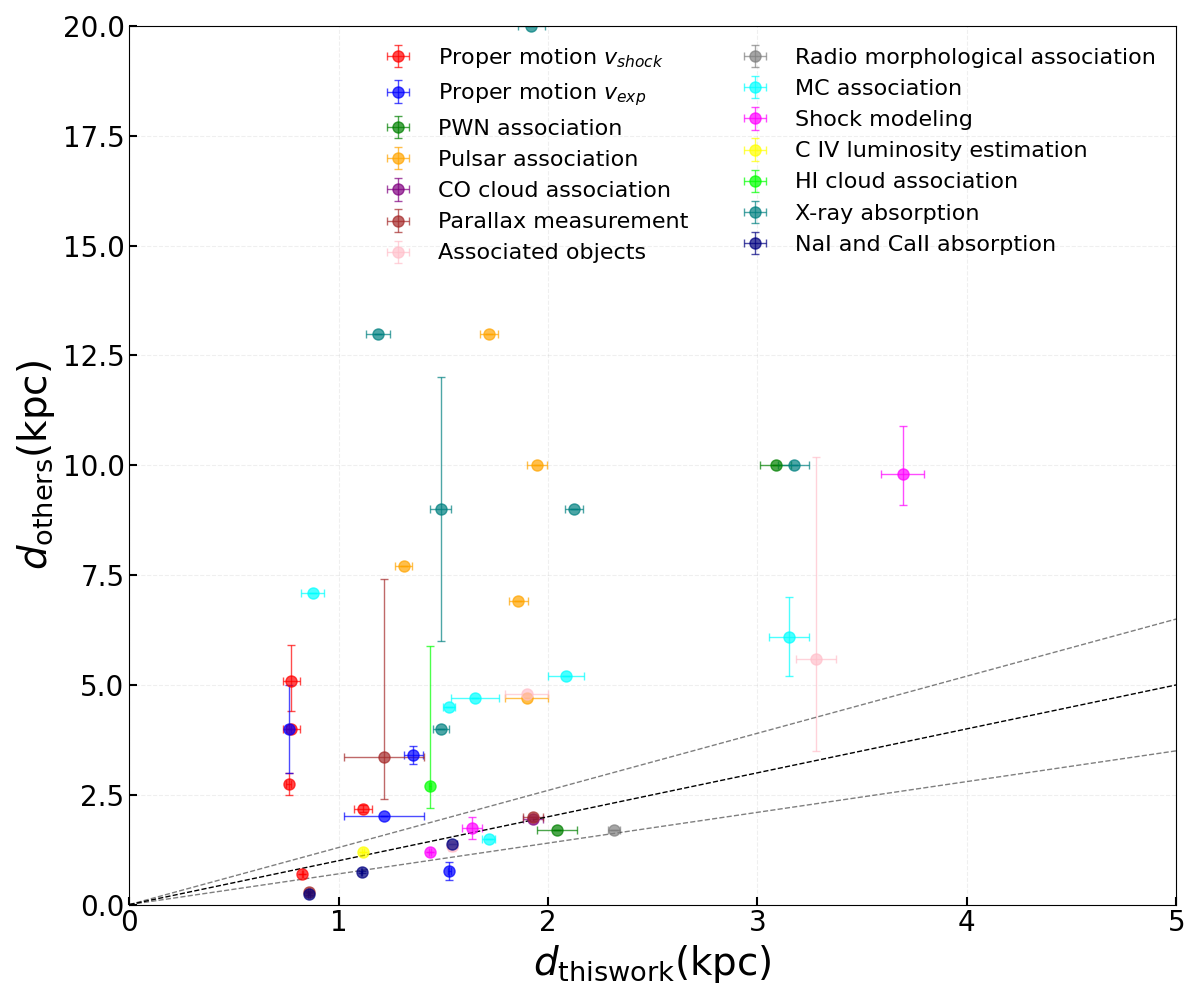}
    \caption{Same as Figure~\ref{fig:duibi_xg}, but for the comparison with distances obtained using other methods.}
    \label{fig:other_comparison}
\end{figure}

We compare the extinction-jump distance candidates obtained in this work with the various independent distance measurements compiled from the literature and calculate their relative differences. Figure~\ref{fig:kin_comparison} shows the comparison between our extinction-jump distance candidates and kinematic distances. A total of 107 SNRs are available for comparison, among which 40 (37.4\%) have distance differences of less than 30\% when the measurement uncertainties are taken into account. Figure~\ref{fig:other_comparison} shows the comparison between our extinction-jump distance candidates and distances obtained using other methods. A total of 37 SNRs are available for comparison, among which 10 (27.0\%) have distance differences of less than 30\% when the measurement uncertainties are taken into account. We use the consistency with these independent literature distances as additional criteria in the subsequent reliability classification of the SNR distances.

\subsection{Overall Statistics and Reliability Classification}

Combining the above comparison results, among the 286 SNR sightlines with clearly identifiable extinction jumps, 260 SNRs have at least one independent non-extinction distance constraint available for comparison. Taking together the comparisons with the $\Sigma-D$ relations, literature distances derived from the $\Sigma-D$ relation, kinematic distances, and other independent methods, 112 SNRs have at least one extinction-jump distance candidate that satisfies the adopted consistency criteria. Specifically, for numerical distance estimates derived from the $\Sigma-D$ relation, kinematic methods, and other independent methods, we consider two distances to be consistent if their relative difference is less than 30\% when the uncertainties in both measurements are taken into account. For comparisons with the $\Sigma-D$ relations themselves, an extinction-jump distance candidate is considered consistent if it satisfies $0.3<R<3$ for at least one of the adopted $\Sigma-D$ relations. For the comparisons with previous extinction-based distance measurements, because similar extinction-based methods may be affected by common line-of-sight dust structures and selection effects, we use these comparisons only for cross-validation and do not include them in the subsequent reliability classification.

Based on the comparisons described above, we classify the 286 SNRs with clearly identifiable extinction jumps into three reliability grades. Grade I comprises 112 SNRs for which at least one extinction-jump distance candidate differs by less than 30\% from an existing independent non-extinction distance measurement when the measurement uncertainties are taken into account, or satisfies the adopted $\Sigma-D$ consistency criterion. In assessing the reliability of the candidate distances, we assign priorities according to the independence and reliability of the different distance determination methods, with kinematic distances given the highest priority, followed by other independent distance measurements, and the $\Sigma-D$ relation assigned the lowest priority. Among the 112 Grade I SNRs, 40 are supported by kinematic distances, 9 are supported by other independent distance measurements in the absence of support from kinematic distances, and 63 are supported solely by the $\Sigma-D$ method. Grade II comprises 26 SNRs that lack independent non-extinction distance constraints; these SNRs may have previous distance measurements based on similar extinction methods or may have no previously reported distance measurements. Therefore, the extinction-jump distances obtained in this work for these objects are regarded only as candidate distance constraints. Grade III comprises 148 SNRs that have independent non-extinction distance constraints available for comparison, but for which none of the extinction-jump distance candidates satisfies the above consistency criteria.

This classification combines multiple independent distance constraints to assess the possible associations between the identified extinction jumps and the corresponding SNRs, while retaining candidate distance constraints that currently lack independent validation. The extinction-jump measurements and their reliability grades are presented in Table~\ref{table1} (the complete table will be available in machine-readable form in the online journal).

Different distance determination methods are subject to different observational selection effects. The identification of extinction jumps requires a sufficient number of stars with reliable distance and color-excess measurements both in front of and behind the corresponding dust structures. For SNRs with small angular sizes, the number of available stars within their projected boundaries may be limited. At large distances or in regions of high extinction, fewer background stars are detectable in optical surveys and satisfy our distance uncertainty criterion. Furthermore, spatially inhomogeneous dust distributions may weaken the observed extinction jumps, while multiple dust structures along the line of sight may complicate the identification of their physical associations with SNRs. Kinematic distance measurements based on H~I absorption generally favor SNRs with sufficiently bright radio continuum emission, while expansion-based distances require measurable proper motions and expansion velocities. In addition, the preferential loss of large, low-surface-brightness SNRs at greater distances may artificially steepen the calibrated \(\Sigma-D\) relation and consequently bias the inferred distances \citep{2026arXiv261214798U}. Therefore, the Grade I sample is influenced by both the detectability of extinction jumps and the availability of independent distance constraints.

\subsection{Spatial Distribution and Spiral Arm Structure}

\begin{figure}
    \centering
    \includegraphics[width=0.8\linewidth]{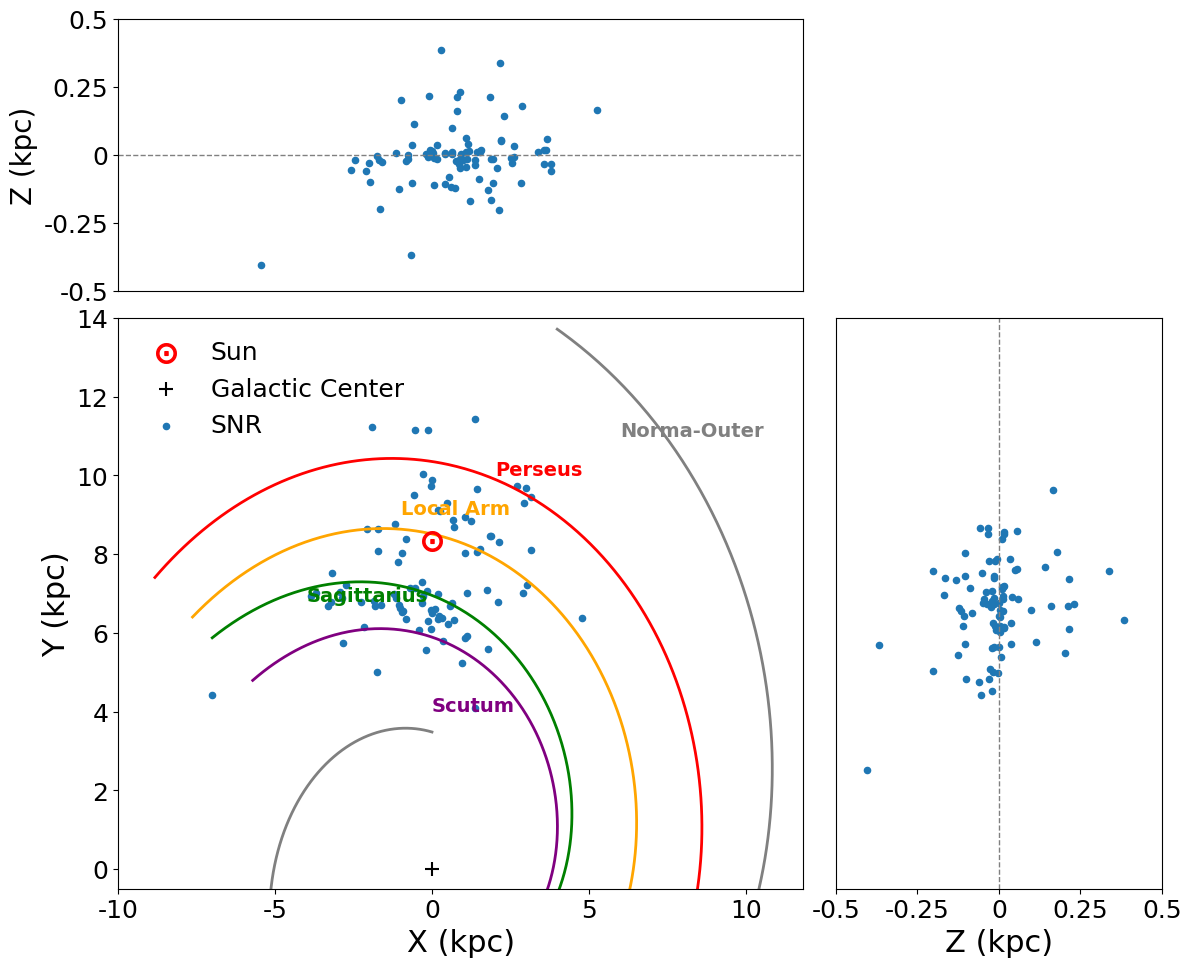}
    \caption{Spatial distribution of Grade I shell-type SNRs in the Milky Way. The main panel shows their distribution in the Galactic $X-Y$ plane, while the upper and right panels show their projections onto the $X-Z$ and $Z-Y$ planes, respectively. The colored solid lines show the parameterized spiral-arm models of \citet{2020MNRAS.493..351C}. The Scutum, Sagittarius, Local, and Perseus Arms are shown in purple, green, orange, and red, respectively. The gray solid line traces the Outer Arm from \citet{2024ascl.soft11013O}. The Sun and Galactic center are marked by a red circle and a black cross, respectively, while the blue points indicate the positions of the Grade I shell-type SNRs.}
    \label{fig:xuanbi}
\end{figure}

Figure~\ref{fig:xuanbi} shows the spatial distribution of 90 Grade I shell-type SNRs relative to the spiral arms of the Milky Way, based on the distances adopted in this work. The colored solid lines represent the parameterized spiral-arm models of \citet{2020MNRAS.493..351C}, while the gray solid line indicates the outer-arm trajectory given by \citet{2024ascl.soft11013O}. The more reliable distance constraints obtained with the extinction-jump method in this work are predominantly concentrated within $\sim5$~kpc. At larger distances, the decreasing number and precision of available stellar distance measurements reduce the sensitivity of the method to extinction structures associated with distant SNRs. The 90 Grade I shell-type SNRs are mainly distributed within or near the Perseus, Local, and Sagittarius Arms, with only a small number located near the Scutum Arm. This distribution illustrates the spatial relationship between the shell-type SNRs with relatively reliable distance constraints in our sample and the spiral structure of the Milky Way. The spatial sampling of SNRs may also vary across the Galaxy owing to differences in the Galactic radio background, interstellar extinction, and the availability of independent distance constraints. In particular, along sightlines crossing multiple spiral arms, extinction caused by foreground dust may reduce the number of observable background stars, making it more difficult to identify extinction jumps associated with SNRs in more distant spiral arms. Consequently, the relative numbers of SNRs observed near different spiral arms may partly reflect these selection effects.

The spatial proximity of some SNRs to the Galactic spiral arms is physically plausible. Galactic spiral arms are enriched in molecular gas and active star-forming regions, where massive stars are predominantly formed. Owing to their relatively short evolutionary lifetimes, massive stars generally undergo limited spatial migration before exploding as core-collapse supernovae, and their explosion sites may therefore remain spatially associated with their birth environments. Studies of supernova distributions in galaxies with prominent spiral structures support this picture. \citet{2016MNRAS.459.3130A} found that core-collapse supernovae exhibit a different distribution relative to spiral arms from Type Ia supernovae, with Type Ibc supernovae preferentially located near the leading edges of spiral arms, consistent with their massive and short-lived progenitors. For supernova remnants, \citet{1997ApJS..112...49M} found spatial associations between some SNRs and star-forming environments, including H~II regions, spiral arms, and molecular clouds, in several nearby spiral galaxies, suggesting that a fraction of these remnants may have originated from Type II or Type Ib/c supernovae. For Galactic SNRs, \citet{2021MNRAS.504.1536V} noted that their overall spatial distribution may, to some extent, reflect the spatial distribution of massive-star formation. However, this connection does not imply that the Galactic SNR population as a whole should be concentrated along spiral arms. \citet{1991ApJ...378...93L}, based on a statistical analysis of the Galactic longitude distributions of SNRs and H~II regions, found no significant evidence for a concentration of SNRs toward spiral arms. Therefore, the spatial proximity of some SNRs to spiral arms found in this work is more appropriately interpreted as a possible indication that these remnants may, to some extent, preserve a spatial connection to the environments in which their massive-star progenitors formed, rather than as evidence that the Galactic SNR population as a whole follows the spiral-arm structure. Meanwhile, the spatial location of an SNR relative to a spiral arm alone is insufficient to uniquely determine the type of its supernova progenitor.

As shown in Figure~\ref{fig:xuanbi}, most of the selected shell-type SNRs are concentrated close to the Galactic plane, indicating a relatively thin vertical distribution. This distribution is broadly consistent with the concentration of young stellar populations and molecular gas toward the Galactic disk, although the present sample is also affected by the distance sensitivity and selection effects of the extinction-jump method.

\section{Summary} \label{sec:cite}
In this work, we apply the extinction-jump method to 310 Galactic supernova remnants (SNRs) from the Green catalog, using the large-scale optical color-excess catalog of \citet{2025ApJS..278...38Y} and the precise stellar distances derived from Gaia DR3 by \citet{2025Sci...387.1209Z}. By constructing extinction--distance profiles along the SNR sightlines and identifying extinction jumps, we systematically constrain the distances to Galactic SNRs.

We construct extinction--distance profiles along the sightlines toward 304 SNRs, among which 286 exhibit clearly identifiable extinction jumps, with multiple extinction jumps commonly found along these sightlines. These features reveal complex, multi-layered dust structures at different distances along the lines of sight toward Galactic SNRs. The physical associations between the identified extinction jumps and the corresponding SNRs are further assessed using independent distance information. By comparing the extinction-jump distance candidates with the $\Sigma-D$ relation, literature $\Sigma-D$-based distances, kinematic distances, and other independent distance constraints, we find that 112 SNRs have at least one extinction-jump distance candidate that satisfies the adopted consistency criteria when measurement uncertainties are taken into account. The more reliable distance constraints are predominantly concentrated within $\sim5$~kpc. At larger distances, the decreasing number and precision of available stellar distance measurements reduce the sensitivity of the extinction-jump method, and the identified jumps may instead trace closer foreground dust structures.

The shell-type SNRs with independently supported extinction-jump distances are mainly located in or near the Perseus, Local, and Sagittarius Arms and are concentrated close to the Galactic plane. These spatial characteristics are broadly consistent with the concentration of young stellar populations and molecular gas toward the Galactic disk, although the observed distribution is also affected by the distance sensitivity and selection effects of the extinction-jump method. Overall, this work provides a large and homogeneous set of extinction--distance profiles and extinction-jump distance candidates along the sightlines toward Galactic SNRs. By combining these measurements with multiple independent distance constraints, we assess the possible associations between the identified dust structures and the corresponding SNRs, providing a useful dataset for future studies of SNR distances, the spatial distribution of Galactic SNRs, and the three-dimensional distribution of interstellar dust.

\section*{Acknowledgments}
We thank Shu Wang for helpful discussions. This work is supported by the National Natural Science Foundation of China (NSFC) under Grant Nos.~12203016, 12133002, 11533002, and 12573026, the Natural Science Foundation of Hebei Province under Grant Nos.~A2022205018, the Science Research Project of the Hebei Provincial Department of Education No. BJ2026095 and No. CYZD2026002, and the College Students' Innovation and Entrepreneurship Training Program of Hebei Normal University under Grant Nos.~202510094027 and 202610094025. W.Y.C. acknowledges support from the scientific research grants of the China Manned Space Project. M.X.S. acknowledges support from the Physics Postdoctoral Research Station at Hebei Normal University.

\bibliography{UV}{}
\bibliographystyle{aasjournalv7}
\newpage

\begin{deluxetable}{ccccccccc}
\small 
\caption{\label{table1}Distances and Extinction-jump Measurements of Galactic Supernova Remnants (Excerpt)}
\tablehead{
\colhead{$Name$} &
\colhead{$RA$} &
\colhead{$Dec$} &
\colhead{$d_{\mathrm{this}}$} &
\colhead{$\Delta E^{\mathrm{jump}}_{G_{BP},G_{RP}}$} &
\colhead{$d_{\mathrm{literature}}$} &
\colhead{Grade} &
\colhead{Type} &
\colhead{$N_\star$}\\
\colhead{(1)} &
\colhead{(2)} &
\colhead{(3)} &
\colhead{(4)} &
\colhead{(5)} &
\colhead{(6)} &
\colhead{(7)} &
\colhead{(8)} &
\colhead{(9)} \\
\colhead{} &
\colhead{$(^{\circ})$} &
\colhead{$(^{\circ})$} &
\colhead{(kpc)} &
\colhead{(mag)} &
\colhead{(kpc)} &
\colhead{} &
\colhead{} &
\colhead{}
}
\startdata
G000.3+00.0 & 266.56 & -28.63 & $1.83 \pm 0.06$ & $0.48 \pm 0.09$ & \shortstack[l]{$5.8^{(\mathrm{7})}$, $5.4^{(\mathrm{12})}$, $6.9^{(\mathrm{14})}$, $8.34^{+0.16}_{-0.16}\,{}^{(\mathrm{15})}$ \\ $\Sigma$-D} & I & S & 91 \\
\noalign{\smallskip\setlength{\arrayrulewidth}{0.2pt}}\hline\noalign{\setlength{\arrayrulewidth}{0.4pt}\smallskip}
G003.1-00.6 & 268.88 & -26.58 & $1.74 \pm 0.10$ & $0.37 \pm 0.05$ & \shortstack[l]{$2.5^{(\mathrm{13})}$, $2.8^{(\mathrm{14})}$, $\Sigma$-D} & I & S & 1105 \\
\noalign{\smallskip\setlength{\arrayrulewidth}{0.2pt}}\hline\noalign{\setlength{\arrayrulewidth}{0.4pt}\smallskip}
G005.5+00.3 & 269.27 & -24.00 & $2.00 \pm 0.11$ & $0.34 \pm 0.08$ & \shortstack[l]{$6.8^{(\mathrm{7})}$, $6.2^{(\mathrm{12})}$, $6.2^{(\mathrm{14})}$, $3.20^{+0.70}_{-0.70}\,{}^{(\mathrm{15})}$} & I & S & 125 \\
\noalign{\smallskip\setlength{\arrayrulewidth}{0.2pt}}\hline\noalign{\setlength{\arrayrulewidth}{0.4pt}\smallskip}
G006.4-00.1 & 270.12 & -23.43 & $2.37 \pm 0.52$ & $0.14 \pm 0.07$ & \shortstack[l]{$0.9^{(\mathrm{14})}$, $1.80^{+0.30}_{-0.30}\,{}^{(\mathrm{15})}$, $1.90^{+0.30}_{-0.30}\,{}^{(\mathrm{39})}$} & I & C & 1980 \\
\noalign{\smallskip\setlength{\arrayrulewidth}{0.2pt}}\hline\noalign{\setlength{\arrayrulewidth}{0.4pt}\smallskip}
G006.5-00.4 & 270.55 & -23.57 & $1.93 \pm 0.19$ & $0.26 \pm 0.09$ & \shortstack[l]{$4.1^{(\mathrm{7})}$, $3.8^{(\mathrm{12})}$, $4.4^{(\mathrm{14})}$, $\Sigma$-D} & I & S & 294 \\
\noalign{\smallskip\setlength{\arrayrulewidth}{0.2pt}}\hline\noalign{\setlength{\arrayrulewidth}{0.4pt}\smallskip}
G007.5-01.7 & 272.50 & -23.17 & $1.37 \pm 0.01$ & $0.56 \pm 0.02$ & \shortstack[l]{$1.0^{(\mathrm{13})}$, $1.7^{(\mathrm{72})}$} & I & S & 7701 \\
\noalign{\smallskip\setlength{\arrayrulewidth}{0.2pt}}\hline\noalign{\setlength{\arrayrulewidth}{0.4pt}\smallskip}
G007.7-03.7 & 274.35 & -24.07 & $2.57 \pm 0.06$ & $0.11 \pm 0.00$ & \shortstack[l]{$4.4^{(\mathrm{7})}$, $4.50^{+1.50}_{-1.50}\,{}^{(\mathrm{8})}$, $4.0^{(\mathrm{12})}$, $3.9^{(\mathrm{14})}$ \\ $4.50^{+1.50}_{-1.50}\,{}^{(\mathrm{15})}$, $\Sigma$-D} & I & S & 968 \\
\noalign{\smallskip\setlength{\arrayrulewidth}{0.2pt}}\hline\noalign{\setlength{\arrayrulewidth}{0.4pt}\smallskip}
G008.7-00.1 & 271.38 & -21.43 & $1.53 \pm 0.03$ & $0.73 \pm 0.03$ & \shortstack[l]{$1.9^{(\mathrm{7})}$, $1.8^{(\mathrm{12})}$, $4.50^{+0.30}_{-0.30}\,{}^{(\mathrm{15})}$, $4.5^{(\mathrm{87})}$} & I & S? & 1356 \\
\noalign{\smallskip\setlength{\arrayrulewidth}{0.2pt}}\hline\noalign{\setlength{\arrayrulewidth}{0.4pt}\smallskip}
G008.9+00.4 & 270.99 & -21.05 & $1.98 \pm 0.10$ & $0.24 \pm 0.04$ & \shortstack[l]{$4.3^{(\mathrm{7})}$, $3.9^{(\mathrm{12})}$, $3.7^{(\mathrm{14})}$, $\Sigma$-D} & I & S & 390 \\
\noalign{\smallskip\setlength{\arrayrulewidth}{0.2pt}}\hline\noalign{\setlength{\arrayrulewidth}{0.4pt}\smallskip}
G013.1-00.5 & 274.00 & -17.82 & $2.18 \pm 0.20$ & $0.38 \pm 0.12$ & \shortstack[l]{$2.8^{(\mathrm{13})}$, $2.8^{(\mathrm{14})}$} & I & S & 1036 \\
\noalign{\smallskip\setlength{\arrayrulewidth}{0.2pt}}\hline\noalign{\setlength{\arrayrulewidth}{0.4pt}\smallskip}
G013.3-01.3 & 274.83 & -18.00 & $2.70 \pm 0.09$ & $0.19 \pm 0.02$ & \shortstack[l]{$3.10^{+0.30}_{-0.30}\,{}^{(\mathrm{15})}$} & I & S? & 3715 \\
\noalign{\smallskip\setlength{\arrayrulewidth}{0.2pt}}\hline\noalign{\setlength{\arrayrulewidth}{0.4pt}\smallskip}
G017.4-02.3 & 277.73 & -14.87 & $3.25 \pm 0.14$ & $0.11 \pm 0.01$ & \shortstack[l]{$4.9^{(\mathrm{7})}$, $4.4^{(\mathrm{12})}$, $3.9^{(\mathrm{14})}$, $\Sigma$-D} & I & S & 1236 \\
\noalign{\smallskip\setlength{\arrayrulewidth}{0.2pt}}\hline\noalign{\setlength{\arrayrulewidth}{0.4pt}\smallskip}
G017.8-02.6 & 278.21 & -14.65 & $4.46 \pm 0.19$ & $0.10 \pm 0.01$ & \shortstack[l]{$5.1^{(\mathrm{7})}$, $4.4^{(\mathrm{12})}$, $3.9^{(\mathrm{14})}$, $\Sigma$-D} & I & S & 369 \\
\noalign{\smallskip\setlength{\arrayrulewidth}{0.2pt}}\hline\noalign{\setlength{\arrayrulewidth}{0.4pt}\smallskip}
G018.8+00.3 & 275.99 & -12.38 & $2.13 \pm 0.10$ & $0.67 \pm 0.09$ & \shortstack[l]{$4.7^{(\mathrm{7})}$, $4.3^{(\mathrm{12})}$, $13.80^{+0.40}_{-0.40}\,{}^{(\mathrm{16})}$, $\Sigma$-D} & I & S & 56 \\
\noalign{\smallskip\setlength{\arrayrulewidth}{0.2pt}}\hline\noalign{\setlength{\arrayrulewidth}{0.4pt}\smallskip}
G018.9-01.1 & 277.46 & -12.97 & $2.36 \pm 0.11$ & $0.18 \pm 0.02$ & \shortstack[l]{$1.8^{(\mathrm{13})}$, $2.10^{+0.40}_{-0.40}\,{}^{(\mathrm{18})}$} & I & C? & 1275 \\
\noalign{\smallskip\setlength{\arrayrulewidth}{0.2pt}}\hline\noalign{\setlength{\arrayrulewidth}{0.4pt}\smallskip}
G019.1+00.2 & 276.23 & -12.12 & $1.77 \pm 0.05$ & $0.39 \pm 0.06$ & \shortstack[l]{$4.0^{(\mathrm{7})}$, $3.6^{(\mathrm{12})}$, $3.3^{(\mathrm{14})}$, $\Sigma$-D} & I & S & 299 \\
\noalign{\smallskip\setlength{\arrayrulewidth}{0.2pt}}\hline\noalign{\setlength{\arrayrulewidth}{0.4pt}\smallskip}
G021.8-03.0 & 280.46 & -11.27 & $1.71 \pm 0.05$ & $0.13 \pm 0.00$ & \shortstack[l]{$2.0^{(\mathrm{14})}$, $0.33^{+0.10}_{-0.10}\,{}^{(\mathrm{19})}$, $\Sigma$-D} & I & S & 1697 \\
\noalign{\smallskip\setlength{\arrayrulewidth}{0.2pt}}\hline\noalign{\setlength{\arrayrulewidth}{0.4pt}\smallskip}
G023.3-00.3 & 278.69 & -8.80 & $2.69 \pm 0.11$ & $0.15 \pm 0.04$ & \shortstack[l]{$2.7^{(\mathrm{7})}$, $2.5^{(\mathrm{12})}$, $4.80^{+0.20}_{-0.20}\,{}^{(\mathrm{16})}$, $\Sigma$-D} & I & S & 35 \\
\noalign{\smallskip\setlength{\arrayrulewidth}{0.2pt}}\hline\noalign{\setlength{\arrayrulewidth}{0.4pt}\smallskip}
G024.7-00.6 & 279.68 & -7.53 & $2.90 \pm 0.10$ & $0.14 \pm 0.01$ & \shortstack[l]{$5.9^{(\mathrm{7})}$, $5.4^{(\mathrm{12})}$, $5.2^{(\mathrm{14})}$, $3.80^{+0.20}_{-0.20}\,{}^{(\mathrm{20})}$} & I & S? & 8 \\
\noalign{\smallskip\setlength{\arrayrulewidth}{0.2pt}}\hline\noalign{\setlength{\arrayrulewidth}{0.4pt}\smallskip}
G025.1-02.3 & 281.29 & -8.00 & $2.67 \pm 0.41$ & $0.13 \pm 0.03$ & \shortstack[l]{$2.6^{(\mathrm{12})}$, $2.2^{(\mathrm{14})}$, $2.70^{+0.30}_{-0.30}\,{}^{(\mathrm{15})}$, $\Sigma$-D} & I & S & 3244 \\
\noalign{\smallskip\setlength{\arrayrulewidth}{0.2pt}}\hline\noalign{\setlength{\arrayrulewidth}{0.4pt}\smallskip}
G032.0-04.9 & 286.50 & -3.00 & $1.88 \pm 0.11$ & $0.12 \pm 0.01$ & \shortstack[l]{$2.1^{(\mathrm{7})}$, $1.9^{(\mathrm{12})}$, $1.6^{(\mathrm{14})}$} & I & S? & 607 \\
\noalign{\smallskip\setlength{\arrayrulewidth}{0.2pt}}\hline\noalign{\setlength{\arrayrulewidth}{0.4pt}\smallskip}
G033.2-00.6 & 283.46 & -0.03 & $3.28 \pm 0.14$ & $0.27 \pm 0.07$ & \shortstack[l]{$6.2^{(\mathrm{7})}$, $5.7^{(\mathrm{12})}$, $\Sigma$-D} & I & S & 64 \\
\noalign{\smallskip\setlength{\arrayrulewidth}{0.2pt}}\hline\noalign{\setlength{\arrayrulewidth}{0.4pt}\smallskip}
G034.7-00.4 & 284.00 & 1.37 & $1.76 \pm 0.08$ & $0.22 \pm 0.03$ & \shortstack[l]{$1.2^{(\mathrm{14})}$, $3.00^{+0.30}_{-0.30}\,{}^{(\mathrm{16})}$} & I & C & 63 \\
\noalign{\smallskip\setlength{\arrayrulewidth}{0.2pt}}\hline\noalign{\setlength{\arrayrulewidth}{0.4pt}\smallskip}
G040.5-00.5 & 286.79 & 6.52 & $1.74 \pm 0.06$ & $0.58 \pm 0.05$ & \shortstack[l]{$4.4^{(\mathrm{7})}$, $4.0^{(\mathrm{12})}$, $3.9^{(\mathrm{14})}$, $3.40^{+0.40}_{-0.40}\,{}^{(\mathrm{15})}$ \\ $\Sigma$-D} & I & S & 27 \\
\noalign{\smallskip\setlength{\arrayrulewidth}{0.2pt}}\hline\noalign{\setlength{\arrayrulewidth}{0.4pt}\smallskip}
... & ... & ... & ... & ... & ... & ... &  ... & ...\\
\enddata
\tablecomments{
Column (1): SNR name.
Columns (2)--(3): Equatorial coordinates (J2000).
Column (4): Adopted extinction-jump distance and its uncertainty.
Column (5): Amplitude of the $E(G_{\rm BP},G_{\rm RP})$ extinction jump.
Column (6): Distance measurements compiled from the literature; superscript numbers indicate the corresponding references listed below.
Column (7): Reliability grade defined in Section~\ref{sec:results}.
Column (8): Morphological type, where S, C, and F denote shell, composite, and filled-center remnants, respectively, and ``?'' indicates an uncertain classification.
Column (9): Number of stars used to construct the extinction--distance profile.
For some Grade I SNRs, ``$\Sigma$-D'' is listed in the literature distance column instead of a numerical distance, indicating that their classification is supported by consistency with the adopted $\Sigma-D$ criterion.
\hfill\break
(The complete machine-readable table will be available in the online journal.)}
\end{deluxetable}

\begin{deluxetable}{ccccccccc}
\small
\tablenum{1}
\tablehead{
\colhead{$Name$} &
\colhead{$RA$} &
\colhead{$Dec$} &
\colhead{$d_{\mathrm{this}}$} &
\colhead{$\Delta E^{\mathrm{jump}}_{G_{BP},G_{RP}}$} &
\colhead{$d_{\mathrm{literature}}$} &
\colhead{Grade} &
\colhead{Type} &
\colhead{$N_\star$} \\
\colhead{(1)} &
\colhead{(2)} &
\colhead{(3)} &
\colhead{(4)} &
\colhead{(5)} &
\colhead{(6)} &
\colhead{(7)} &
\colhead{(8)} &
\colhead{(9)} \\
\colhead{} &
\colhead{$(^{\circ})$} &
\colhead{$(^{\circ})$} &
\colhead{(kpc)} &
\colhead{(mag)} &
\colhead{(kpc)} &
\colhead{} &
\colhead{} &
\colhead{}
}
\startdata
G043.9+01.6 & 286.46 & 10.50 & $1.94 \pm 0.10$ & $0.38 \pm 0.03$ & \shortstack[l]{$2.5^{(\mathrm{7})}$, $2.2^{(\mathrm{12})}$, $1.8^{(\mathrm{14})}$, $3.10^{+1.20}_{-1.20}\,{}^{(\mathrm{23})}$} & I & S? & 465 \\
\noalign{\smallskip\setlength{\arrayrulewidth}{0.2pt}}\hline\noalign{\setlength{\arrayrulewidth}{0.4pt}\smallskip}
G049.2-00.7 & 290.96 & 14.10 & $2.55 \pm 0.11$ & $0.42 \pm 0.13$ & \shortstack[l]{$2.1^{(\mathrm{7})}$, $2.0^{(\mathrm{12})}$, $2.5^{(\mathrm{14})}$, $5.40^{+0.60}_{-0.60}\,{}^{(\mathrm{16})}$} & I & S? & 151 \\
\noalign{\smallskip\setlength{\arrayrulewidth}{0.2pt}}\hline\noalign{\setlength{\arrayrulewidth}{0.4pt}\smallskip}
G053.6-02.2 & 294.71 & 17.23 & $2.61 \pm 0.07$ & $0.11 \pm 0.01$ & \shortstack[l]{$3.9^{(\mathrm{7})}$, $3.5^{(\mathrm{12})}$, $3.1^{(\mathrm{14})}$, $7.80^{+0.60}_{-0.60}\,{}^{(\mathrm{15})}$ \\ $\Sigma$-D} & I & S & 765 \\
\noalign{\smallskip\setlength{\arrayrulewidth}{0.2pt}}\hline\noalign{\setlength{\arrayrulewidth}{0.4pt}\smallskip}
G054.4-00.3 & 293.33 & 18.93 & $2.17 \pm 0.07$ & $0.16 \pm 0.02$ & \shortstack[l]{$2.5^{(\mathrm{7})}$, $2.3^{(\mathrm{12})}$, $6.60^{+0.60}_{-0.60}\,{}^{(\mathrm{22})}$, $\Sigma$-D} & I & S & 895 \\
\noalign{\smallskip\setlength{\arrayrulewidth}{0.2pt}}\hline\noalign{\setlength{\arrayrulewidth}{0.4pt}\smallskip}
G063.7+01.1 & 296.97 & 27.75 & $3.04 \pm 0.07$ & $0.20 \pm 0.05$ & \shortstack[l]{$3.80^{+1.50}_{-1.50}\,{}^{(\mathrm{24})}$} & I & F & 134 \\
\noalign{\smallskip\setlength{\arrayrulewidth}{0.2pt}}\hline\noalign{\setlength{\arrayrulewidth}{0.4pt}\smallskip}
G065.1+00.6 & 298.67 & 28.58 & $3.21 \pm 0.08$ & $0.15 \pm 0.01$ & \shortstack[l]{$2.6^{(\mathrm{7})}$, $2.3^{(\mathrm{12})}$, $1.8^{(\mathrm{14})}$, $8.80^{+0.60}_{-0.60}\,{}^{(\mathrm{15})}$ \\ $\Sigma$-D} & I & S & 5947 \\
\noalign{\smallskip\setlength{\arrayrulewidth}{0.2pt}}\hline\noalign{\setlength{\arrayrulewidth}{0.4pt}\smallskip}
G065.7+01.2 & 298.04 & 29.43 & $1.27 \pm 0.03$ & $0.21 \pm 0.01$ & \shortstack[l]{$1.30^{+0.40}_{-0.40}\,{}^{(\mathrm{15})}$} & I & F & 710 \\
\noalign{\smallskip\setlength{\arrayrulewidth}{0.2pt}}\hline\noalign{\setlength{\arrayrulewidth}{0.4pt}\smallskip}
G067.7+01.8 & 298.63 & 31.48 & $5.16 \pm 0.08$ & $0.20 \pm 0.02$ & \shortstack[l]{$9.5^{(\mathrm{7})}$, $8.6^{(\mathrm{12})}$, $7.5^{(\mathrm{14})}$, $\Sigma$-D} & I & S & 376 \\
\noalign{\smallskip\setlength{\arrayrulewidth}{0.2pt}}\hline\noalign{\setlength{\arrayrulewidth}{0.4pt}\smallskip}
G069.0+02.7 & 298.33 & 32.92 & $1.68 \pm 0.02$ & $0.36 \pm 0.02$ & \shortstack[l]{$1.60^{+0.70}_{-0.70}\,{}^{(\mathrm{15})}$, $1.5^{(\mathrm{61})}$} & I & ? & 12152 \\
\noalign{\smallskip\setlength{\arrayrulewidth}{0.2pt}}\hline\noalign{\setlength{\arrayrulewidth}{0.4pt}\smallskip}
G069.7+01.0 & 300.67 & 32.72 & $3.24 \pm 0.09$ & $0.29 \pm 0.09$ & \shortstack[l]{$7.8^{(\mathrm{7})}$, $7.1^{(\mathrm{12})}$, $6.3^{(\mathrm{14})}$, $\Sigma$-D} & I & S & 223 \\
\noalign{\smallskip\setlength{\arrayrulewidth}{0.2pt}}\hline\noalign{\setlength{\arrayrulewidth}{0.4pt}\smallskip}
G073.9+00.9 & 303.56 & 36.20 & $2.75 \pm 0.09$ & $0.32 \pm 0.03$ & \shortstack[l]{$4.0^{(\mathrm{7})}$, $3.7^{(\mathrm{12})}$, $3.4^{(\mathrm{14})}$, $4.20^{+0.80}_{-0.80}\,{}^{(\mathrm{15})}$} & I & S? & 1156 \\
\noalign{\smallskip\setlength{\arrayrulewidth}{0.2pt}}\hline\noalign{\setlength{\arrayrulewidth}{0.4pt}\smallskip}
G074.0-08.5 & 312.75 & 30.67 & $1.11 \pm 0.00$ & $0.10 \pm 0.00$ & \shortstack[l]{$0.7^{(\mathrm{7})}$, $0.6^{(\mathrm{12})}$, $0.74^{+0.03}_{-0.03}\,{}^{(\mathrm{107})}$, $\Sigma$-D} & I & S & 54000 \\
\noalign{\smallskip\setlength{\arrayrulewidth}{0.2pt}}\hline\noalign{\setlength{\arrayrulewidth}{0.4pt}\smallskip}
G078.2+02.1 & 305.21 & 40.43 & $1.46 \pm 0.06$ & $0.38 \pm 0.03$ & \shortstack[l]{$1.2^{(\mathrm{7})}$, $1.1^{(\mathrm{12})}$, $2.10^{+0.40}_{-0.40}\,{}^{(\mathrm{25})}$, $\Sigma$-D} & I & S & 1096 \\
\noalign{\smallskip\setlength{\arrayrulewidth}{0.2pt}}\hline\noalign{\setlength{\arrayrulewidth}{0.4pt}\smallskip}
G082.2+05.3 & 304.75 & 45.50 & $1.54 \pm 0.02$ & $0.31 \pm 0.02$ & \shortstack[l]{$1.3^{(\mathrm{7})}$, $1.2^{(\mathrm{12})}$} & I & S & 4521 \\
\noalign{\smallskip\setlength{\arrayrulewidth}{0.2pt}}\hline\noalign{\setlength{\arrayrulewidth}{0.4pt}\smallskip}
... & ... & ... & ... & ... & ... & ... &  ... & ...\\
\enddata
\tablerefs{
(1) \cite{2025ApJ...988..176C}
(2) \cite{2020ApJ...891..137Z};
(3) \cite{2019MNRAS.488.3129Y};
(4) \cite{2026AJ....171..307Z};
(5) \cite{2020AA...639A..72W};
(6) \cite{2018ApJS..238...35S};
(7) \cite{2013ApJS..204....4P};
(8) \cite{1986MNRAS.223..487M};
(9) \cite{2019JApA...40....7H};
(10) \cite{2016ApJ...816....1K};
(11) \cite{1998ApJ...504..761C};
(12) \cite{2014SerAJ.189...25P}.
(13) \cite{2019SerAJ.199...23S};
(14) \cite{2025SerAJ.211...45U};
(15) \cite{2022ApJ...940...63R};
(16) \cite{2018AJ....155..204R};
(17) \cite{2021Univ....7..338R};
(18) \cite{2020JHEPGC...6....9R};
(19) \cite{2020MNRAS.493.2188G};
(20) \cite{2018MNRAS.477.2243R};
(21) \cite{2018OPhyJ...4....1R};
(22) \cite{2017ApJ...843..119R};
(23) \cite{2020ApJ...900..155Z};
(24) \cite{1997AJ....114.2068W};
(25) \cite{2013MNRAS.436..968L};
(26) \cite{2008ApJ...674..936J};
(27) \cite{2007AA...465..907T};
(28) \cite{2014ApJ...784L..26K};
(29) \cite{2019AA...627A..75A};
(30) \cite{2000AJ....119..281G};
(31) \cite{1999MNRAS.305..724G};
(32) \cite{2015ApJ...806..265H};
(33) \cite{2005AA...431L...9C};
(34) \cite{2011AA...531A..35G};
(35) \cite{2012MNRAS.421.2593T};
(36) \cite{2009AA...507..841G};
(37) \cite{2013AA...560A..18K};
(38) \cite{2018MNRAS.480..134M};
(39) \cite{2002AJ....124.2145V};
(40) \cite{2001ApJ...560..236K};
(41) \cite{2018MNRAS.473.1705S};
(42) \cite{2004ApJ...616..247Y};
(43) \cite{1986ApJ...303..465F};
(44) \cite{1981AA....99...17R};
(45) \cite{1993AJ....105.1060P};
(46) \cite{2017MNRAS.464.3029R};
(47) \cite{1986ApJ...309..667R};
(48) \cite{2006MNRAS.369..416R};
(49) \cite{2003ApJ...594..326G};
(50) \cite{2004MNRAS.352.1405C};
(51) \cite{2004PASA...21...82R};
(52) \cite{2003ApJ...598.1005F};
(53) \cite{2017AA...597A.116K};
(54) \cite{1985ApJ...296..461B};
(55) \cite{2014MNRAS.438.1813L};
(56) \cite{2008AA...480L..25L};
(57) \cite{2012ApJ...760...25L};
(58) \cite{2010ApJ...712.1147J};
(59) \cite{2008AJ....136.1477L};
(60) \cite{1994ApJ...434..635H};
(61) \cite{2013ApJ...777...14P};
(62) \cite{2019PASP..131k4301T};
(63) \cite{2016ApJ...817...36S};
(64) \cite{2003ApJ...585..324W};
(65) \cite{2015ApJ...798...82A};
(66) \cite{2008ApJ...689..231V};
(67) \cite{2001ApJ...547..995G};
(68) \cite{2004AA...424..583B};
(69) \cite{2010ApJ...725..894H};
(70) \cite{1995ApJ...440..706R};
(71) \cite{1968AJ.....73..535T};
(72) \cite{2008ApJ...681..320R};
(73) \cite{2014PASJ...66...20Y};
(74) \cite{2009ApJ...700L..34C};
(75) \cite{2009ApJ...700L.158G};
(76) \cite{2000ApJ...545..385L};
(77) \cite{1994ApJ...437..781F};
(78) \cite{2011ApJ...739...39A};
(79) \cite{2016ApJ...833....4Z};
(80) \cite{2003ApJ...596.1137D};
(81) \cite{2019ApJ...871...92F};
(82) \cite{2006ApJ...645..337H};
(83) \cite{2015MNRAS.448.3196D};
(84) \cite{2011PASP..123.1262N};
(85) \cite{2011ApJ...733...41M};
(86) \cite{2007MNRAS.374.1441S};
(87) \cite{2009ApJ...694L..16H};
(88) \cite{2011ApJ...741...14B};
(89) \cite{1994AA...284..573A};
(90) \cite{2003ApJ...588..852K};
(91) \cite{1992MNRAS.254..686G};
(92) \cite{2020MNRAS.498.5194F};
(93) \cite{1991ApJ...374..218L};
(94) \cite{2013AA...549A..53P};
(95) \cite{2010ApJ...709..823K};
(96) \cite{2025RAA....25i5001L};
(97) \cite{2003ApJ...589..253B};
(98) \cite{2014ApJ...785..118H};
(99) \cite{2016PASJ...68S..26B};
(100) \cite{2019PASJ...71...61S};
(101) \cite{1999ApJ...511..142S};
(102) \cite{2014PASJ...66...68Y};
(103) \cite{2013PASJ...65...99M};
(104) \cite{2003ApJ...592..941H};
(105) \cite{2004PASJ...56.1059Y};
(106) \cite{2024ApJ...968..136K};
(107) \cite{2018MNRAS.481.1786F};
(108) \cite{1999ApJ...515L..25C};
(109) \cite{2002AA...391..705W}
}
\end{deluxetable}
\clearpage

\clearpage


\end{CJK*}
\end{document}